\documentclass[letterpaper, 10pt, conference]{ieeeconf}      

\IEEEoverridecommandlockouts                              
\usepackage{amsmath}

\usepackage{amsthm}
\usepackage{amsfonts}
\usepackage{xcolor}
\makeatletter
\def\endfigure{\end@float}
\def\endtable{\end@float}
\makeatother
\usepackage{cite}
\usepackage[caption=false,font=footnotesize]{subfig}
\usepackage{graphicx}

\usepackage[hidelinks]{hyperref} 
\makeatletter
\usepackage{fix-cm}
\makeatother

\newtheorem{lemma}{Lemma}
\newtheorem{example}{Example}
\newtheorem{theorem}{Theorem}
\newtheorem{remark}{Remark}
\newtheorem{corollary}{Corollary}

\newtheorem{proposition}{Proposition}
\newtheorem{assumption}{Assumption}
\newtheorem{problem}{Problem}
\usepackage{amssymb}

\title{\LARGE \bf 
A Bregman Divergence Approach for Tracking of Linear Systems with Convex Costs 
}
\author{ Joudi Hajar, Soon-Jo Chung, Fred Y. Hadaegh, Babak Hassibi
\thanks{The authors are in the Division of Engineering, Caltech. Emails:
        {\tt\small \{jhajar,sjchung,hadaegh,hassibi\}@caltech.edu}}%
}
\usepackage{comment}
\usepackage{etoolbox}


\AtBeginEnvironment{align}{%
  \setlength{\abovedisplayskip}{1.5pt}%
  \setlength{\abovedisplayshortskip}{1.5pt}%
}
\AtEndEnvironment{align}{%
  \setlength{\belowdisplayskip}{1.5pt}%
  \setlength{\belowdisplayshortskip}{1.5pt}%
}
\AtBeginEnvironment{equation}{%
  \setlength{\abovedisplayskip}{1.5pt}%
  \setlength{\abovedisplayshortskip}{1.5pt}%
}
\AtEndEnvironment{equation}{%
  \setlength{\belowdisplayskip}{1.5pt}%
  \setlength{\belowdisplayshortskip}{1.5pt}%
}
\AtBeginEnvironment{aligned}{%
  \setlength{\abovedisplayskip}{1.5pt}%
  \setlength{\abovedisplayshortskip}{1.5pt}%
}
\AtEndEnvironment{aligned}{%
  \setlength{\belowdisplayskip}{1.5pt}%
  \setlength{\belowdisplayshortskip}{1.5pt}%
}

\begin{document}

\maketitle
\thispagestyle{empty}
\pagestyle{empty}
\begin{abstract}
Finite-horizon tracking arises in two closely related settings: state-reference tracking, in which only a desired state trajectory is prescribed, and feasible nominal tracking, in which a dynamically feasible nominal state--input reference trajectory is given. Under quadratic costs, both admit explicit solutions, but with different structures: the first yields the classical linear quadratic tracking (LQT) controller, namely a state-feedback law augmented by a preview term computed offline from the full reference by a backward recursion, while the second reduces in deviation coordinates to linear quadratic regulation (LQR). Many applications, however, require nonquadratic convex penalties which encode desired properties, for which this tractability is generally lost. In this paper, we study a class of Bregman divergence (BD) based tracking objectives that extends both settings while preserving a tractable dynamic programming recursion. For state-reference tracking under deterministic dynamics, we construct a BD objective that separates the state from the state reference and yields an explicit nonlinear state-feedback law augmented by a preview term analogous to that in LQT. For state-reference tracking under stochastic dynamics, we show that a direct extension of the deterministic formulation induces a shifted effective reference, and we introduce a formulation with reference--noise coupling that removes this shift, recovers deterministic tracking and stochastic regulation as limiting cases, and yields exact certainty equivalence under symmetric zero-mean disturbances when the cost-to-go gap is quadratic. For feasible nominal tracking under stochastic dynamics, we show that the problem reduces to the BD regulation problem of \cite{ourpaper}, and thus also admits an explicit controller.
\end{abstract}
\section{Introduction}\label{sec:intro}

Finite-horizon tracking for linear systems arises in two closely related but distinct settings \cite{bryson_ho75,anderson_moore90};

\begin{itemize}
\item \emph{Setting 1: State-reference tracking.}
A desired state trajectory is provided a priori, usually by a higher-level planner or reference generator. In general, this trajectory need not satisfy the linear system dynamics \cite{paden2016survey}. The goal is therefore to compute an admissible control sequence that tracks the prescribed state reference while minimizing control effort and state deviation.

\item \emph{Setting 2: Feasible nominal tracking.}
A nominal state--input trajectory satisfying the dynamics is provided a priori, usually through a preceding planning or nominal-design stage. The controller therefore only needs to regulate deviations about this nominal motion in the presence of uncertainties and disturbances.
\end{itemize}
These two settings \emph{may} arise sequentially in practice: in Setting~1, a prescribed state reference gives rise to a dynamically feasible nominal state--input reference trajectory, which is then tracked by a lower-level controller in Setting~2.

Under quadratic state, input and terminal costs, the two settings admit explicit solutions, but with different structures. For Setting~1, dynamic programming (DP) yields the classical \emph{Linear Quadratic Tracking (LQT)} controller: it is causal in the current state, but noncausal in the predefined reference and augmented by a preview term computed offline from the full reference by a backward recursion, where a Riccati recursion computes the feedback gains and a second backward recursion computes the preview term \cite{bryson_ho75,anderson_moore90,bertsekas_dp,tomizuka75_preview,tomizuka75_discrete_preview,katayama85_preview}.

This preview structure is one of the main practical strengths of LQT. It keeps the online computation light, exploits future reference information proactively, and yields a smoothed motion rather than matching the reference pointwise \cite{xu2020preview,li2021previewconstraints,tomizuka1987zpetc}. For Setting~2, by contrast, the availability of a dynamically feasible nominal state--input pair allows a change of variables to deviation coordinates, reducing the problem to regulation and recovering the familiar linear quadratic regulator/Gaussian (LQR/LQG) \cite{anderson_moore90}.

The limitation is that the same quadratic structure that makes LQT and LQR/LQG analytically solvable is also restrictive. It imposes Euclidean penalties and does not naturally capture features such as state or input constraints, quartic penalties, or exponential-type costs. In adjacent fields such as signal processing and machine learning, nonquadratic convex penalties are routinely used to induce precisely such behaviors \cite{donoho2005sparse,recht2010guaranteed,ruby2020binary}. In tracking control and regulation, by contrast, explicit closed-form synthesis has remained largely tied to quadratic objectives. This is because for general convex costs, the value function, i.e., the optimal cost-to-go, no longer remains tractable due to noise expectations and explicit dependence on the reference trajectory. In practice, such richer objectives are typically handled by model predictive control solved online over short horizons \cite{mayne00_mpc}.

However, our recent works \cite{ourpaper,ourpaper3} showed that special classes of convex cost functions constructed from Bregman divergences (BDs) extend classical $H_2$/LQR and $H_\infty$ regulation beyond quadratic objectives while still admitting explicit closed-form controllers. The resulting optimal controllers are nonlinear state-feedback laws characterized by generalized Riccati-like equations, which identify conditions under which the convex stage costs and value functions ensure the existence of closed-form optimal controllers. These works also show that BDs serve as a generalization for quadratic costs due to their properties that play the role of quadratic algebra, such as the law of cosines and completion-of-squares \cite{bregman1967relaxation}.

These results make BDs a natural candidate for extending stochastic tracking, and not only regulation, beyond quadratic costs. In this paper, we extend finite-horizon tracking with both state-only references and feasible nominal state--input reference trajectories to nonquadratic objectives by designing BD-based tracking costs. We derive explicit state-feedback controllers in both settings and identify structural conditions under which the DP recursion remains analytically tractable.

The main contributions are as follows.
\begin{itemize}
\item \emph{Setting~1-A: state-reference tracking under deterministic dynamics.}
We construct a BD tracking objective which effectively separates the current state from the state reference. We show that the Bellman recursion remains analytically tractable and that the resulting design preserves the classical LQT structure: an explicit nonlinear state-feedback law is augmented by a reference-dependent term computed offline from the full reference by a backward recursion.
\item \emph{Setting~1-B: state-reference tracking under stochastic dynamics.}
We show that directly extending the deterministic Bregman tracking objective in Setting 1-A to the stochastic setting under symmetric zero-mean disturbances can induce a shifted effective reference. We then introduce a formulation with reference--noise coupling that removes this shift, recovers deterministic tracking and stochastic regulation as limiting cases, and yields exact certainty equivalence when the cost-to-go gap is quadratic.

\item \emph{Setting~2: tracking about a feasible nominal trajectory under stochastic dynamics.}
We formulate the problem using BD costs on deviations from the nominal trajectory and show that it reduces exactly to the BD regulation problem developed in \cite{ourpaper}, yielding an explicit controller.
\end{itemize}
Setting~1 is the main focus of this paper and precedes Setting~2 in the overall control hierarchy. For exposition, however, we treat Setting~2 first. After reviewing BDs and classical LQT in Section~\ref{sec:prelim}, Section~\ref{sec:nonquad_tracking} formulates and solves Setting~2 and then motivates the distinct formulation needed for state-only references. Sections~\ref{sec:bregman_tracking} and \ref{sec:bregman_tracking2} then formulate and solve Settings~1-A and~1-B, respectively. Section~\ref{sec:simulations} presents simulation results, and Section~\ref{sec:conc} concludes the paper.

\section{Preliminaries}\label{sec:prelim}

\subsection{Notation}
The set of real numbers is denoted by $\mathbb{R}$ and $\mathbb{E}$ denotes expectation. For a matrix $X$, $X^\top$ is its transpose. For symmetric matrices $M$ and $N$, $M\succeq N$ means $M-N$ is positive semidefinite and $M\succ N$ means positive definite.

For a proper closed convex function $f:\mathbb{R}^n\to\mathbb{R}\cup\{+\infty\}$, the Fenchel conjugate is
\[
f^\ast(y)=\sup_{x\in\mathbb{R}^n} \{x^\top y - f(x)\}.
\]
If $f$ is differentiable, $\nabla f(y)$ is the gradient of $f$ at $y$. %

\subsection{Bregman Divergence}\label{sec:prelim_breg}
\textcolor{black}{Let \(\phi:\mathbb R^n\to\mathbb R\cup\{+\infty\}\) be proper,
closed, and strictly convex, and differentiable on
\(\operatorname{int}(\operatorname{dom}\phi)\ \).
For \(x\in\operatorname{dom}\phi\) and \(y\in \operatorname{int}(\operatorname{dom}\phi)\), the BD is defined \cite{bregman1967relaxation} as:}
\begin{equation}
    D_\phi(x, y) = \phi(x) - \phi(y) - \nabla \phi(y)^\top (x - y).
    \label{eq:bregman_divergence}
\end{equation}
This divergence quantifies the difference between the value of the convex function at $x$ and its first-order Taylor approximation around $y$ evaluated at $x$. While $D_\phi(x, y)$ shares some properties with a distance metric, it is neither symmetric nor does it satisfy the triangle inequality---thus it is classified as a divergence rather than a metric.

\begin{example}\label{example:1}
    \emph{Squared Euclidean Distance:} Let $\phi(x) = \frac{1}{2} \|x\|_2^2$. Substituting into the definition of BD yields:
$D_\phi(x, y) = \frac{1}{2} \|x\|_2^2 - \frac{1}{2} \|y\|_2^2 - y^\top (x - y) = \frac{1}{2} \|x - y\|_2^2.$
\end{example}

Since BD retains the quadratic and higher-order terms in $\phi(\cdot)$, it shares many properties similar to quadratics. 

\begin{lemma}\label{lemm:one}
    The following holds \cite{bregman1967relaxation,banerjee05bregman}:
    \begin{itemize}
        \item \emph{\textbf{Non-Negativity}}: $D_\phi(x, y) \geq 0$ with equality if and only if $x = y$.
        \item \emph{\textbf{Law of Cosines:}} For any three points $x, y, z $, the following identity holds:
        \begin{align}
            D_\phi(x, y) = &D_\phi(x, z)+ D_\phi(z, y) \nonumber \\ & - \left( \nabla \phi(y) - \nabla \phi(z) \right)^\top (x - z).
            \label{eq:law_of_cosines}
        \end{align}
        \item \emph{\textbf{Convexity}}: For any fixed $y$, $D_\phi(\cdot,y)$ is convex.
        \item  \emph{\textbf{Completion of Squares:}} For two strictly convex functions $\phi_1$ and $\phi_2$, and points $x, y, z $, the following identity holds:
        \begin{align}
            D_{\phi_1}(x, y) + D_{\phi_2}(x, z) = &D_{\phi_1 + \phi_2}\left(x, x^\ast\right)  + D_{\phi_1}\left(x^\ast, y\right) \nonumber \\ & + D_{\phi_2}\left(x^\ast, z\right),
            \label{eq:completion_of_squares}
        \end{align}
        where $x^\ast$ satisfies:
        \begin{equation}
            \nabla (\phi_1 + \phi_2)(x^\ast) = \nabla \phi_1(y) + \nabla \phi_2(z).
        \end{equation}
        \item \emph{\textbf{Expectation Property}}: Let $x $ be deterministic and $y(w)$ be random. Then:
        \begin{equation}\label{eq:breg_exp_prop}
            \mathbb{E}_w[D_\phi(x, y(w))] = D_\phi(x, \mu) +\mathbb{E}_w[D_\phi(\mu, y(w))],
        \end{equation}
        where $\mu = \nabla \phi^\ast(\mathbb{E}[\nabla \phi(y(w))])$.
    \end{itemize}
\end{lemma}

These properties make BD a versatile tool in various optimization applications.

\subsection{Tracking with Quadratic Costs}\label{sec:problem}
Consider the discrete-time linear time invariant system:
\begin{align}
    x_{k+1} = A x_k + B u_k + w_k,
    \label{eq:lti}
\end{align}
over a finite horizon $k=0,\dots,\textcolor{black}{N-1}$,
where \( x_k \in \mathbb{R}^n \) is the state, \( u_k \in \mathbb{R}^m \) is the control input, \( A \in \mathbb{R}^{n \times n} \) and \( B \in \mathbb{R}^{n \times m} \) are constant system matrices, and \( w_k  \in \mathbb{R}^n \) is a zero-mean noise with covariance \( W \). 

\subsubsection*{\textbf{Tracking about a feasible nominal trajectory}}\label{subsec:regime1}
     Given an optimal feasible trajectory $(x_{\mathrm{d},k},u_{\mathrm{d},k})$ that satisfies
\begin{equation}\label{eq:feasible_pair}
x_{\mathrm{d},k+1}=Ax_{\mathrm{d},k}+Bu_{\mathrm{d},k}.
\end{equation} and given $x_0=\bar x_0$, the problem is to minimize over $\{u_k\}$:
\begin{equation}\label{eq:quad_feasible_track}
\begin{aligned}
&\min_{\{u_k\}}\!\mathbb{E}_{\{w_k\}}\!\!\Big[\!\!\sum_{k=0}^{N-1}\!\!\!\Big(\!\!
\|x_{\!k}\!-\!x_{\!\mathrm{d},k}\|_{Q_{\!k}}^2\!\!+\!\!\|u_{k}\!-\!u_{\mathrm{d},k}\|_{R_{\!k}}^2
\!\!\Big)\!\!\!+\!\!\|x_{\!N}\!\!-\!x_{\!\mathrm{d},N}\|_{P\!_{\!N}}^2\!\!\Big]\!\!\\
&\text{subject to}\ \eqref{eq:lti}. 
\end{aligned}
\end{equation}

with $\|z\|_M^2 := z^\top M z,$ 
and the symmetric matrices $Q_k\succeq0$, $R_k\succ0$,
and $P_N\succeq0$. With deviations $e_k:=x_k-x_{\mathrm{d},k}$, $v_k:=u_k-u_{\mathrm{d},k}$, we obtain $e_{k+1}=Ae_k+Bv_k+w_k$
and \eqref{eq:quad_feasible_track} becomes an LQR/LQG problem in $(e_k,v_k)$ where the solution is given by:
\begin{equation}
u_k^\star(x_k)= u_{\mathrm{d},k}-K_k (x_k -x_{\mathrm{d},k}),
\end{equation}
with
$K_k=(R_k+B^\top P_{k+1}B)^{-1}B^\top P_{k+1}A$ and $\{P_k\}$ satisfies $P_k=Q_k+A^\top P_{k+1}A-A^\top P_{k+1}B(R_k+B^\top P_{k+1}B)^{-1}B^\top P_{k+1}A.$

\subsubsection*{\textbf{State-reference tracking}}\label{subsec:regime2}
In this setting, only a reference state sequence $\{x_{\mathrm{d},k}\}_{k=0}^N$ is prescribed in the objective; it need not be dynamically feasible.

In the finite horizon, given $\{x_{\mathrm{d},k}\}_{k=0}^N$ and $x_0=\bar x_0$, the problem is to minimize over $\{u_k\}$:
\begin{align}
&\min_{\{u_k\}}\mathbb{E}_{\{w_k\}}\!\!\Big[\! \!\sum_{k=0}^{N-1}\!\!\Big(\!\|x_k-x_{\mathrm{d},k}\|_{Q_k}^2\!\!+\!\|u_k\|_{R_k}^2\!\Big)\!\!+\!\|x_N\!-\!x_{\mathrm{d},N}\|_{P_N}^2\!\Big]\nonumber \\ &\text{subject to}\ \eqref{eq:lti}\label{eq:lqt_quad}.
\end{align}

The solution to the problem is given by:
\begin{equation}\label{eq:lq_track_policy_finite}
u_k^\star(x_k)= -K_k x_k + L_k s_{k+1},
\end{equation}
with
$K_k=(R_k+B^\top P_{k+1}B)^{-1}B^\top P_{k+1}A,\qquad
L_k=(R_k+B^\top P_{k+1}B)^{-1}B^\top P_{k+1}.$
The matrices $\{P_k\}$ satisfy
$P_k=Q_k+A^\top P_{k+1}A-A^\top P_{k+1}B(R_k+B^\top P_{k+1}B)^{-1}B^\top P_{k+1}A,$
and the centers $\{s_k\}$ satisfy the following \emph{backward center recursion:}
\begin{equation}\label{eq:backwardLQT}
\begin{aligned}
   & P_k s_k = Q_k x_{\mathrm{d},k} + (A-BK_k)^\top P_{k+1}s_{k+1},\\
& P_N\ \text{given},\quad s_N=x_{\mathrm{d},N}.
\end{aligned}
\end{equation}
The optimal policy in \eqref{eq:lq_track_policy_finite} is affine in \(x_k\), with preview term \(L_ks_{k+1}\) computed offline by \eqref{eq:backwardLQT} from the full reference sequence. Thus finite-horizon LQT consists of a Riccati recursion for \(\{P_k\}\) and a separate backward recursion over the reference for \(\{s_k\}\). Details are given in the extended paper \cite[Appendix]{cdc2026extended}.

\section{Tracking with Convex Costs}\label{sec:nonquad_tracking}
We now replace the quadratic penalties in the two tracking settings of Section \ref{sec:problem} by general convex costs. In feasible nominal tracking, the problem can be rewritten in deviation coordinates and reduced directly to the BD regulation problem of \cite{ourpaper}, thereby inheriting an explicit controller. In state-reference tracking, this reduction \textcolor{black}{isn't necessarily possible} because the reference need not satisfy the dynamics. A naive substitution of quadratic penalties by generic convex functions then typically destroys Bellman closure. Therefore, to preserve DP tractability, we reformulate the state-reference tracking problem directly with BDs, first in the deterministic setting (Section \ref{sec:bregman_tracking}) and then under stochastic disturbances (Section \ref {sec:bregman_tracking2}). 

\subsection{Assumptions}
\begin{assumption}\label{asum:q}
{\color{black}For each \(k<N\), the functions
\(q_k:\mathbb R^n\to[0,+\infty]\),
\(r_k:\mathbb R^m\to[0,+\infty]\), and the terminal
cost \(p_N=q_N\) are proper, lower semicontinuous,
level-bounded, and strictly convex. Each such function \(f\) is differentiable on
\(C_f:=\operatorname{int}(\operatorname{dom}f)\),
with $0\in C_f,~f(0)=0,~ \nabla f(0)=0.$
}
\end{assumption}

\begin{assumption}\label{asum:AB}
The system matrix \(A\) is invertible, and the input matrix \(B\) is full rank.
\end{assumption}
\begin{assumption}\label{asum:w}
\textcolor{black}{The disturbances \(\{w_k\}\) are mutually independent, and each $w_k$ has a symmetric distribution about the origin (\(\mathbb E[w_k]=0\)).}
\end{assumption}
\begin{assumption}\label{asum:even}
The functions $p_N(\cdot)$ and $q_k(\cdot), ~\forall k$ are even.
\end{assumption}
{\color{black}
Under Assumption~\ref{asum:q}, each conjugate \(f^*\)
is convex, nonnegative, and continuously differentiable
on \(\operatorname{int}(\operatorname{dom}f^*)\).
Moreover,
\(
0\in\operatorname{int}(\operatorname{dom}f^*),
~
f^*(0)=0,~ \nabla f^*(0)=0
\)
\cite{rockafellar1998variational}.
If \(f\) is even, then \(f^*\) is even and
\(\nabla f\) is odd on \(C_f\).
For \(v\in C_f\) and
\(\eta\in\operatorname{int}(\operatorname{dom}f^*)\),
conjugacy gives
\(
\eta=\nabla f(v)
\quad\Longleftrightarrow\quad
v=(\nabla f)^{-1}(\eta)=\nabla f^*(\eta).
\)
}

Assumptions \ref{asum:w}-\ref{asum:even} will only be used in the stochastic setting, where symmetry is needed to eliminate bias under expectation. In Assumption \ref{asum:AB}, the invertibility of \(A\) holds for
models obtained by exact sampling of a finite-dimensional
continuous-time LTI system, and a rank-deficient $B$ can be compressed to full rank.

\subsection{Tracking about a feasible nominal trajectory with convex costs}\label{sec:trackregul}
Given the nominal pair $(x_{\mathrm{d},k},u_{\mathrm{d},k})$ which is dynamically feasible, we choose a formulation such that after rewriting the problem in deviation coordinates about the reference trajectory, the problem reduces exactly to the BD regulation problem studied in \cite{ourpaper}.

\begin{problem}\label{pb:tarck1}
     Given a feasible nominal trajectory $(x_{\mathrm{d},k},u_{\mathrm{d},k})$ that satisfies
\begin{equation}\label{eq:feasible_pair_breg}
x_{\mathrm{d},k+1}=Ax_{\mathrm{d},k}+Bu_{\mathrm{d},k}.
\end{equation} and given $x_0=\bar x_0$, minimize over $\{u_k\}$
\begin{equation}\label{eq:quad_feasible_track2}
\begin{aligned}
&\min_{\{u_k\}}\!\mathbb{E}_{\{w_k\}}\!\!\Big[\!\!\sum_{k=0}^{N-1}\!\!
\!D_{q_{k+1}}\!(\!Ax_k\!\!+\!\!Bu_k\!\!-\!x_{\mathrm{d},k+1},\!-\!w_k)\!\!+\!r_k(\!u_k\!\!-\!u_{\mathrm{d},k})\!\Big]\!\\
&\text{subject to}\ \eqref{eq:lti}, 
\end{aligned}
\end{equation}
with $p_N(\cdot):=q_N(\cdot)$ which penalizes the terminal state $x_N$.
\end{problem}

With deviations $e_k:=x_k-x_{\mathrm{d},k}$, $v_k:=u_k-u_{\mathrm{d},k}$, \eqref{eq:quad_feasible_track2} becomes exactly the regulation problem of \cite{ourpaper} in $(e_k,v_k)$:
\begin{equation}\label{eq:quad_feasible_track222}
\begin{aligned}
&\min_{\{v_k\}}\mathbb{E}_{\{w_k\}}\Big[\!\!\sum_{k=0}^{N-1}\!
\!D_{q_{k+1}}\!(Ae_k\!+\!Bv_k,\!-w_k)\!+\!r_k(v_k)\Big] \\
&\text{subject to} ~ e_{k+1}=Ae_k+Bv_k+w_k
\end{aligned}
\end{equation}
Under Assumptions \ref{asum:q}--~\ref{asum:even},  we specialize the results of \cite{ourpaper} to give the following optimal controller:
\begin{equation}\label{eq:optimal_controller1}
    u_k^\star = u_{\mathrm{d},k}+\nabla r_k^\ast \Bigl(-2B^\top A^{-\top}  M_k (x_k-x_{\mathrm{d},k})\Bigr),
\end{equation}
where $M_k$ is a positive definite matrix and $q_k,r_k$ are strictly convex, even, nonnegative functions such that $(M_k,q_k,r_k)$ satisfy the Riccati-like equations:
\begin{align}
    &p^\ast_{k+1}(\xi)+ r^\ast_{k} \Bigl( B^\top  \xi\Bigr)=\frac{1}{4}\xi^\top AM_{k}^{-1}A^\top \xi\label{eq:pqr1_reg1}\quad \forall \xi\\
    &p_{k}(x):=q_{k}(x)+x^\top M_{k}x \quad \forall x.\label{eq:pqr2_reg1}
\end{align}
\textcolor{black}{Note in \eqref{eq:pqr2_reg1}, $p_k(x)$ generates the DP value-function; requiring $p_k(x)-q_k(x):=m_k(x)$ to be quadratic, namely $m_k(x)=x^TM_kx$, preserves tractability. }As in \cite{ourpaper}, the design is coupled: one cannot prescribe $q_k$, $r_k$, and $M_k$ independently while retaining explicit synthesis. In practice, the designer chooses the state penalty $q_k$ and then selects $M_k\succ0$ %
\textcolor{black}{for $k<N$,} so that the induced $r_k^\ast$ by \eqref{eq:pqr1_reg1} is convex, which can be done using a convex program. Alternatively, one may prescribe $r_k$ and induce $q_k$; see \cite{ourpaper} for the details.

Here in this setting, the controller only regulates deviations about the planned trajectory. We use this case mainly as a baseline and keep it brief. The remainder of the paper focuses on Setting~1, where only a state reference is given and the preview recursion must be synthesized within the control design itself.

\subsection{Deterministic state-reference tracking with convex costs}\label{subsec:naive_nonquad}
We begin with the deterministic setting ($w_k\equiv 0$).
For the system \[x_{k+1}=Ax_k+Bu_k,\]
a direct generalization of LQ tracking replaces quadratic penalties by general convex functions:
\[
\min_{\{u_k\}} \sum_{k=0}^{N-1} \Big( q_k(x_k-x_{\mathrm{d},k}) + r_k(u_k) \Big) + p_N(x_N-x_{\mathrm{d},N})
\]
While this formulation is convex over the trajectory $(x_{0:N},u_{0:N-1})$, it typically destroys DP tractability: even if one postulates a value function of the form $V_k(x)=p_k(x-s_k)$, the Bellman optimality conditions generally do not yield a simple recursion for $(p_k,s_k)$ analogous to the
Riccati and center recursions of LQT \eqref{eq:backwardLQT}. This
obstruction already appears in the deterministic problem,
before stochastic noise is introduced.

We therefore need a different formulation for state-only references. In the next section, we introduce a BD objective that restores a Riccati-like backward recursion, first in deterministic dynamics and then in the stochastic case.

\section{A Tractable State-Reference Tracking Formulation via Bregman Divergences - The Deterministic Case }\label{sec:bregman_tracking}

We now turn to the state-only reference problem in deterministic dynamics. We replace the quadratic LQT objective by a BD formulation chosen so that the Bellman recursion remains tractable.

\subsection{Problem Formulation and Theorem Statement}
\begin{problem}\label{pb:noudB2} Given $\{x_{\mathrm{d},k}\}_{k=0}^N$ and $x_0=\bar x_0$, minimize over $\{u_k\}$:
\begin{equation}\label{eq:bregman_finite}
\begin{aligned}
    &\min_{\{u_k\}} \quad \sum_{k=0}^{N-1} \Big(D_{q_k}(x_k,x_{\mathrm{d},k})+r_k(u_k)\Big)+D_{p_N}(x_N,x_{\mathrm{d},N})\\
    &\text{subject to}\quad x_{k+1}=Ax_k+Bu_k.
\end{aligned}
\end{equation}
\end{problem}

The objective \eqref{eq:bregman_finite} measures state-tracking error through BD terms \(D_{q_k}(x_k,x_{\mathrm d,k})\), thereby separating the current state from the desired state while preserving convexity and nonnegativity. Unlike the naive convex replacement in Section~\ref{subsec:naive_nonquad}, this structure retains the basic Bellman recursion of finite-horizon LQT as shown in Theorem \ref{thm:controller_synthesis}.

\begin{theorem}
\label{thm:controller_synthesis}
Let Assumptions \ref{asum:q}, \ref{asum:AB} hold. Let $m_k(x)=x^\top M_k x$ with $M_k \succ 0$. Suppose there exist convex and nonnegative functions: \( q_k(\cdot),p_N(\cdot),r_k(\cdot) \),  matrices $M_k \succ 0$ and centers $s_k$ with $s_N=x_{\mathrm d,N}$ such that, for each $k=0,\dots,N-1$, the Riccati-like equations below are satisfied:
\begin{align}
&\nabla{p_{k}}(s_{k})= \nabla {q_{k}}(x_{\mathrm{d},k}) + 2M_k A^{-1}s_{k+1}\label{eq:thm_pqr1}\\
      &\!-\!B\nabla r_{\!k}\!^\ast\!(\!-\!B^\top\!\xi)+\nabla{p^\ast_{k+1}}\Bigl(\!\xi+\nabla{p_{k+1}}(s_{k+1}) \Bigr)\nonumber\\&\qquad\qquad\qquad\quad~~~~=\!\!\frac{1}{2}AM^{-1}_{k}A^{\top}\xi+\!s_{k+1} ~~\forall\xi\label{eq:thm_pqr_grad}\\
    &p_k(x):=q_k(x)+x^\top M_kx ~~\forall x,\label{eq:thm_pqr2}
\end{align}
for $k\in0\cdots N-1$. Then, the optimal control law, which solves \eqref{eq:bregman_finite}, is explicitly given by
\begin{equation}\label{eq:optimal_controller}
    u_{k}^\ast(x_k)=\nabla r_{k}^\ast\Bigl(-2B^\top A^{-\top}M_{k}\bigl(x_{k}-A^{-1}s_{k+1} \bigr) \Bigr).
\end{equation}
\end{theorem}
A proof sketch is given in Appendix \ref{app:dp_det_draftflow}. 

Theorem~\ref{thm:controller_synthesis} preserves the main architecture of classical LQT. The solution is characterized by two backward recursions: \eqref{eq:thm_pqr_grad} is a Riccati-like relation linking the compatible state and input penalties, and \eqref{eq:thm_pqr1} is a center recursion which propagates the reference backward in time. Once these relations are satisfied, the resulting causal controller is given in closed form \eqref{eq:optimal_controller} and is generally nonlinear.

\begin{remark}
DP recursions introduce the gap: $m_k(x):=p_k(x)-q_k(x)$ where $p_k(\cdot)$ \textcolor{black}{generates} the cost-to-go at time $k$. For simplicity, Theorem~\ref{thm:controller_synthesis} assumes a quadratic gap $m_k(x)=x^\top M_kx$. However, the result extends to more general strictly convex gap functions $m_k(\cdot)$; see \cite[Appendix]{cdc2026extended}.%
\end{remark}

Finally, Corollary~\ref{corr:1} shows that the classical LQT is recovered as a special case.

\begin{corollary}\label{corr:1}
Under quadratic costs $q_k(x)=\frac{1}{2}x^\top Q_kx$, $r_k(u)=\frac{1}{2}u^\top R_ku$, and  $p_N(x)=\frac{1}{2}x^\top P_Nx$, equations \eqref{eq:thm_pqr1}-\eqref{eq:thm_pqr2} yield the standard Riccati recursion with the standard $s_k$ recursion, and \eqref{eq:optimal_controller} yields the standard LQT controller.
\end{corollary}

\subsection{Controller synthesis and cost design}
\label{subsec:finite_horizon_method}
Theorem~\ref{thm:controller_synthesis} identifies the conditions under which the Bellman recursion remains analytically tractable. As equation~\eqref{eq:thm_pqr_grad} couples the state penalty $q_k(\cdot)$, the control penalty $r_k(\cdot)$, the gap matrix $M_k$ and the final cost $p_N(\cdot)$, these objects cannot be prescribed independently. Instead, we show in the three-step synthesis procedure below how to design compatible costs. %

\paragraph{Offline cost design }
Choose either the state penalty $q_k(\cdot)$ or the input penalty $r_k(\cdot)$ together with a quadratic gap $m_k(x)=x^\top M_k x$ with $M_k\succ 0$:
\begin{itemize}
\item \textbf{Choose $q_k$:} Specify \(q_k(\cdot)\),\textcolor{black}{ \(p_N(\cdot)=q_N(\cdot)\), %
and choose \(M_k\succ0\)}.Then \(p_k(x)=q_k(x)+x^\top M_kx\) is fixed independently of the reference, while the compatible \(r_k(\cdot)\) (equivalently \(r_k^\ast(\cdot)\)) is obtained from \eqref{eq:thm_pqr_grad} once the center \(s_{k+1}\) is computed, and therefore depends on the future reference values \(\{x_{\mathrm d,j}\}_{j=k+1}^N\) through \(s_{k+1}\).
\item \textbf{Choose $r_k$:} Alternatively, one may prescribe $r_k(\cdot)$ and induce $q_k(\cdot)$ through the same relation; see the extended paper \cite[Appendix]{cdc2026extended}.
\end{itemize}
When $q_k$ and $p_N$ are prescribed, $M_k$ must be chosen so that the induced $r_k^\ast$ is convex and well-posed. For fully or over-actuated systems ($m\geq n)$, a convenient sufficient condition is $\frac{1}{2}AM_k^{-1}A^\top-\nabla^2 p_{k+1}^\ast(\tilde\xi)\succ0
~ \forall\,\tilde\xi,$
or equivalently, 
\begin{equation}\label{eq:convexity_condition_method}
M_k-A^\top M_{k+1}A
\prec
\frac{1}{2}A^\top\nabla^2 q_{k+1}(\tilde x)A
\quad \forall\,\tilde x,\forall k= 0\!\cdots \!N\!\!-\!\!1,
\end{equation}
with $M_N=0$. This condition can be checked or enforced offline as a convex feasibility problem, see Appendix \ref{app:chooseq_imp}.

\paragraph{Backward center recursion (offline, reference-dependent)}
Given the full reference $\{x_{\mathrm d,k}\}_{k=0}^N$, set $s_N=x_{\mathrm d,N}$ and compute $\{s_k\}$ backward for $k=N-1,\dots,0$ via \eqref{eq:thm_pqr1}:
\begin{equation}
\nabla p_k(s_k)=\nabla q_k(x_{\mathrm d,k})+2M_kA^{-1}s_{k+1}.
\label{eq:s_recursion_method}
\end{equation}
\textcolor{black}{Assuming \eqref{eq:s_recursion_method} has a solution
\(s_k\in\operatorname{int}(\operatorname{dom}p_k)\);
strict convexity makes this solution unique.}
This is the nonquadratic analog of the classical LQT preview-center recursion.

\paragraph{Online execution (causal state feedback)}

With $\{s_k\}$ precomputed, the controller is implemented causally using \eqref{eq:optimal_controller}.
Equivalently, when $B$ is invertible, the same law may be interpreted as steering the system toward the implicit state $y_k := \nabla p_{k+1}^\ast\!\bigl(\xi_k+\nabla p_{k+1}(s_{k+1})\bigr), \textcolor{black}{~\text{with }\xi_k:=2A^{-\top}M_k(x_k-A^{-1}s_{k+1})},$ through
$u_k^\star = B^{-1}(y_k-Ax_k).$ 

\section{A Tractable State-Reference Tracking Formulation via Bregman Divergences - The Stochastic Case}\label{sec:bregman_tracking2}
We now consider the stochastic dynamics
\begin{equation}\label{eq:stoch_dyn}
x_{k+1}=Ax_k+Bu_k+w_k.
\end{equation}
In the stochastic Bregman regulation problem of \cite{ourpaper}, the disturbance naturally enters the Bregman stage cost through the second argument, yielding terms of the form
$D_{q_{k+1}}(Ax_k+Bu_k,-w_k)$, which was used also in Section \ref{sec:trackregul}, Equation \eqref{eq:quad_feasible_track222}. Starting from the deterministic state-only reference objective in \eqref{eq:bregman_finite}, a first direct extension is to replace $x_{\mathrm d,k+1}$ with $x_{\mathrm d,k+1}-w_k$. We record this approach first because it is conceptually simple, however, we show that it shifts the effective target and is generally reliable with low-variance noise. We then present a dual-coordinate fusion that avoids this shift while reducing to deterministic tracking when $w_k\equiv0$ and to the stochastic regulation formulation when $x_{\mathrm d,k}\equiv0$.

\subsection{Method 1: disturbance absorbed into the reference (naive method)}
\label{subsec:method2_naive}

\begin{problem}\label{pb:stoch_naive}
Given $x_0=\bar x_0$, and defining: $p_N(\cdot):=q_N(\cdot)$, solve
\begin{align*}
\min_{\{u_k\}_{k=0}^{N-1}}
\;\mathbb E&\!\Big[
\sum_{k=0}^{N-1}\!
D_{q_{k+1}}\!\Big(\!Ax_k\!+\!Bu_k,\;x_{\mathrm d,k+1}\!-w_k\Big)
\!+\!r_k(u_k)\!\Big],
\end{align*}
subject to \eqref{eq:stoch_dyn}.
\end{problem}

\paragraph*{Why Method 1 can fail}
Under expectation, Method~1 behaves as if it were tracking a shifted effective target. Indeed, for any deterministic \(z\),
\begin{align*}
&\mathbb E\!\left[D_{q_{k+1}}(z,\;x_{\mathrm d,k+1}-w_k)\right]\\
&=
D_{q_{k+1}}\!\Big(
z,\;
\nabla q_{k+1}^\ast\!\big(\mathbb E[\nabla q_{k+1}(x_{\mathrm d,k+1}-w_k)]\big)
\Big)
+C_k,
\end{align*}
where \(C_k\) is independent of \(z\). Hence Method~1 effectively tracks the shifted reference
\begin{equation}\label{eq:ref_shift}
\bar x_{\mathrm d,k+1}
:=
\nabla q_{k+1}^\ast\!\big(\mathbb E[\nabla q_{k+1}(x_{\mathrm d,k+1}-w_k)]\big).
\end{equation}
\textcolor{black}{For nonquadratic $q_{k+1}$, the effective reference in
(27) can differ from the prescribed reference $x_{\mathrm d,{k+1}}$.} %
\textcolor{black}{Thus Method~1 can significantly distort the intended target. This motivates the alternative construction below.}
\subsection{Method 2: reference--noise fusion through the dual map}
\label{subsec:method1_used}

To avoid the reference shift of Method~1, we combine the reference and disturbance after mapping them through the gradient \(\nabla q_{k+1}\), rather than subtracting them directly. Specifically, we define the random fused target
\begin{equation}\label{eq:dual_fusion_def}
\tilde x_{\mathrm d,k+1}
:=
\nabla q_{k+1}^\ast\!\Big(
\nabla q_{k+1}(x_{\mathrm d,k+1})+\nabla q_{k+1}(-w_k)
\Big),
\end{equation}
and define the terminal fused target analogously using \(p_N\). This leads to the following objective.

\begin{problem}\label{pb:stoch_used}
Given $x_0=\bar x_0$, solve
\begin{align}\label{eq:method1_obj}
&\min_{\{u_k\}}
\mathbb E_{\{w_k\}}\!\Big[\!
\sum_{k=0}^{N-1} \!\! D_{q_{k+1}}\!\Big(\!
Ax_k\!\!+\!\!Bu_k,
\tilde x_{\mathrm d,k+1}
\Big)\!\!+\!r_k(u_k)\Big]
\end{align}
subject to \eqref{eq:stoch_dyn}.
\end{problem}

Problem \ref{pb:stoch_used} is a valid stochastic extension of the deterministic Problem \ref{pb:noudB2} as it recovers the two expected limiting cases:
\begin{itemize}
\item If \(w_k\equiv 0\), then \(\nabla q_{k+1}(-w_k)=\nabla q_{k+1}(0)=0\), so \(\tilde x_{\mathrm d,k+1}=x_{\mathrm d,k+1}\) and \eqref{eq:method1_obj} reduces to the deterministic objective \eqref{eq:bregman_finite} up to the fixed initial term \(D_{q_0}(x_0,x_{\mathrm d,0})\); with \(p_N=q_N\), the terminal costs match as well.
\item If \(x_{\mathrm d,k+1}\equiv 0\), then \(\tilde x_{\mathrm d,k+1}
=\nabla q_{k+1}^\ast(\nabla q_{k+1}(-w_k))=-w_k\), so \eqref{eq:method1_obj} reduces to the stochastic regulation objective of \cite{ourpaper} (see \eqref{eq:quad_feasible_track222}).
\end{itemize}

We interpret the formulation in Problem \ref{pb:stoch_used} as follows. The fused stage term admits a useful decomposition. Using the three-point identity \eqref{eq:law_of_cosines} for BDs together with \eqref{eq:dual_fusion_def}, one obtains, for each stage and any $y_k:=Ax_k+Bu_k$,
\begin{align*}
&\mathbb E_{w_k}D_{q_{k+1}}(y_k,\tilde x_{\mathrm d,k+1})
=\mathbb E_{w_k}C_k(w_k,x_{\mathrm d,k+1})\\
&\!+\!\mathbb E_{w_k}\Big[\!D_{q_{k+1}}(y_k,-w_k)
\!+\!\!D_{q_{k+1}}(y_k,x_{\mathrm d,k+1})\!\!-\!\!D_{q_{k+1}}(y_k,0)\!\Big]
\end{align*}
where $C_k(w_k,x_{\mathrm d,k+1})$ is independent of $y_k$. Thus Method~2 combines a Bregman term that accounts for the disturbance, \(D_{q_{k+1}}(Ax_k+Bu_k,-w_k)\), with a term that tracks the reference, \(D_{q_{k+1}}(Ax_k+Bu_k,x_{\mathrm d,k+1})\), while subtracting the baseline term \(D_{q_{k+1}}(Ax_k+Bu_k,0)\) to avoid double counting. The same interpretation applies to the last stage.

As in \cite{ourpaper}, exact certainty equivalence in the stochastic setting requires the expected cost-to-go gap to remain in the same tractable class. This motivates the quadratic-gap restriction imposed in the proposition below, as in \cite{ourpaper} and Section~\ref{sec:trackregul}.

\begin{proposition}
\label{prop:certainty_equivalence}
Let Assumptions~\ref{asum:q}--~\ref{asum:even} hold. 
{\color{black}For fixed centers
\(\tilde t_k\) (defined in Appendix \ref{app:stochastic_dp}), and $k\in0\cdots N-1$, restrict the cost-to-go gap to the quadratic form
\begin{equation}
V_k(x,\tilde t_k)\!:=\!D_{m_k}(x,\tilde t_k)\!=\!(x\!-\!\tilde t_k)^\top M_{k}(x\!-\!\tilde t_k),\label{eq:V}
\end{equation}
where \(m_k(x)=x^\top M_kx,~M_k\succ 0\) and $ M_N=0$. 
Then,}
\begin{align}
&\mathbb E_{w_k}\Big[D_{q_{k+1}}(Ax_k+Bu_k,\tilde x_{\mathrm d,k+1})
+V_{k+1}(x_{k+1})\Big] \nonumber\\
&=\!
D_{q_{k+1}}\!(Ax_k\!\!+\!\!Bu_k,x_{\mathrm d,k+1})
\!\!+\!\!V_{k+1}\!(Ax_k\!\!+\!\!Bu_k)\!+C_k,\label{eq:prop}
\end{align}
where \(C_k\) is independent of \((x_k,u_k)\). Consequently, up to an additive constant, \textcolor{black}{the stochastic
one-step minimization agrees with its noise-free counterpart.} %
\end{proposition}

\begin{corollary}[Exact Certainty Equivalence]
\label{cor:stoch_controller}
Under Proposition~\ref{prop:certainty_equivalence} and the conditions of
Theorem \ref{thm:controller_synthesis}, the optimal  controller for Problem~\ref{pb:stoch_used} is given by the nonlinear feedback law \eqref{eq:optimal_controller}. The centers \(\{s_k\}\) are generated by the same backward recursion \eqref{eq:thm_pqr1}, and the same Riccati-like identity \eqref{eq:thm_pqr_grad} applies, with \(m_k(x)=x^\top M_kx\) restricted to be quadratic.
\end{corollary}

The proofs of Proposition \ref{prop:certainty_equivalence} and  Corollary \ref{cor:stoch_controller} are in Appendix~\ref{app:stochastic_dp}. 

Consequently, the stochastic state-only reference problem reduces exactly to the deterministic problem treated in Section~\ref{sec:bregman_tracking}. Controller synthesis is therefore the same as in Section~\ref{subsec:finite_horizon_method}, with two additional requirements: in order for the expectations that depend on $(x_k,u_k)$ in Proposition~\ref{prop:certainty_equivalence} to vanish, \(m_k\) must be quadratic and \(q_k,p_N\) must be even. If \(q_k\) is specified first, then \(M_k\) can be chosen using \eqref{eq:convexity_condition_method}. If instead \(r_k\) is specified first, the construction of Appendix D in the extended paper is no longer valid as it does not ensure that the induced \(q_k\) and \(p_N\) are even; we do not pursue that extension here.

In summary, Method~1 in Section \ref{subsec:method2_naive} is the natural stochastic extension of the deterministic Bregman tracking objective with state-only references, however, under expectation, it induces a shifted effective reference. Method~2 in Section \ref{subsec:method1_used} avoids this reference shift, recovers deterministic tracking with state-only references when $w_k\equiv0$ and stochastic regulation when $x_{\mathrm d,k}\equiv 0$, and under a quadratic gap yields exact certainty equivalence.

\section{Simulations}\label{sec:simulations}

We illustrate the proposed framework on safety-control examples. For feasible nominal tracking, safety is enforced through a tube around a feasible nominal trajectory. For deterministic and stochastic state-reference tracking, safety is enforced by requiring the trajectory to remain inside a prescribed convex region, so the controller plans directly within that region. 
\subsection{Feasible nominal tracking}
Given a feasible nominal trajectory $(x_{\mathrm{d},k},u_{\mathrm{d},k})$, consider a scalar system where $a=1.07, b=1$. 
We would like to keep the state in the safe zone, such that $$x_{\mathrm{d},k}-t\leq x_k\leq x_{\mathrm{d},k}+t,~~  k=1\cdots N.$$ So, we define the following state cost function:
\begin{align}
q_k(x_k) &= 
\begin{cases}
\tilde q~ x_k^2 & \text{if } |x_k| \leq t, \quad t>0\\
  +\infty & \text{if } |x_k| > t
\end{cases} 
\end{align}
with $\tilde q\!=\!1$, $\forall k\!=\! 1\!\cdots\! N\!\!-\!\!1$. $q_N(x_N)=p_N(x_N)$ is defined similarly to $q_k$ with   $\tilde p\!=\!1.3.$
We choose $t=0.1$, $m_k=0.3 ~\forall k<N$ which is feasible. Based on \eqref{eq:pqr1_reg1}, the optimal controller is:
\begin{align*}
u^\star_k(x_k) =
\begin{cases}
u_{\mathrm{d},k}+\Bigl(-\dfrac{a}{b}   + \dfrac{m_k}{a b (m_k + 1)} \,\Bigr) (x_k-x_{\mathrm{d},k}), \\ \text{if } \left| \dfrac{2m_k}{a} (x_k-x_{\mathrm{d},k}) \right| \leq 2 (m_k + 1) t, \\[10pt]
u_{\mathrm{d},k}\!-\!\dfrac{a}{b} \, (x_k\!-\!\!x_{\mathrm{d},k}) \!+ \!\!\dfrac{t \cdot \text{sign}(x_k\!-\!x_{\mathrm{d},k})}{b}, \text{ ow} 
\end{cases}
\end{align*}

\begin{figure}[t]
    \centering
    \includegraphics[width=0.8\linewidth]{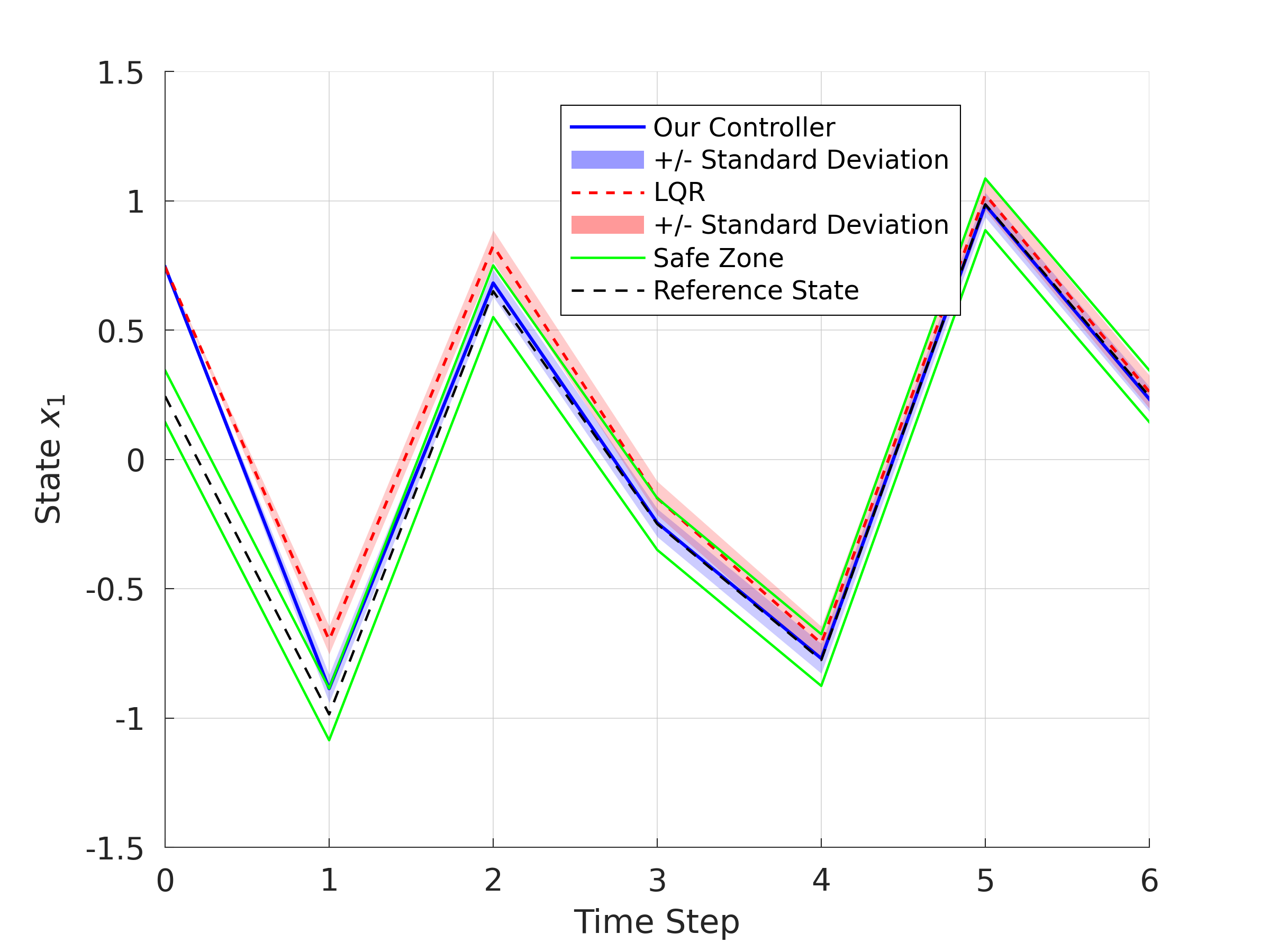}
    \caption{State trajectories over time under Gaussian noise \( \mathcal N(0,0.01)\) symmetrically truncated to \((-0.099,0.099)\) averaged over 100 trials.}
    \label{fig:sim_phase2}
\end{figure}

\begin{figure}[t]
    \centering
    
    \includegraphics[width=0.55\linewidth]{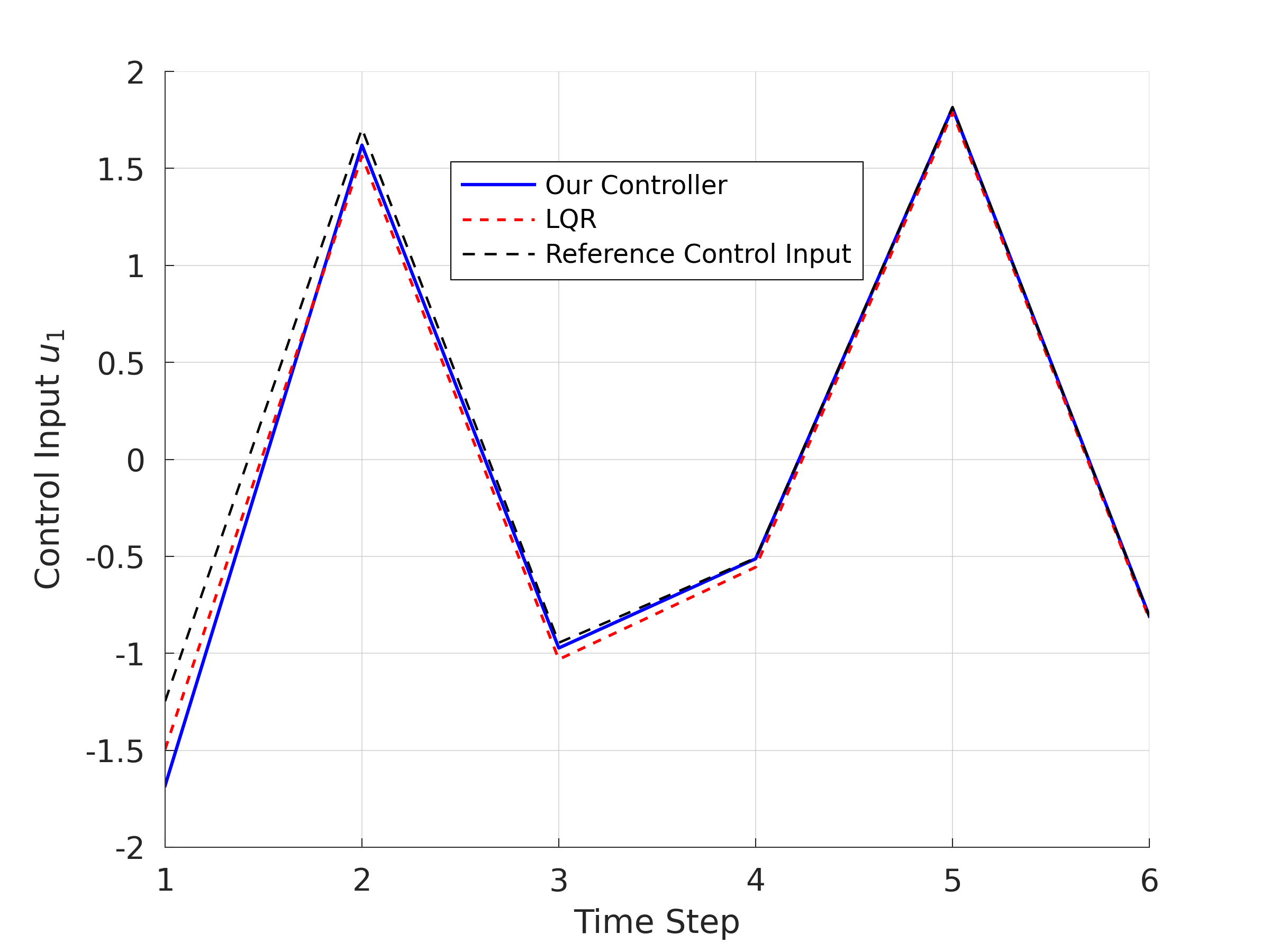}
    \caption{Control input over time \textcolor{black}{under Gaussian noise \( \mathcal N(0,0.01)\) symmetrically truncated to \((-0.099,0.099)\) averaged over 100 trials}.}
    \label{fig:sim_controls2}
\end{figure}

We compare against unconstrained LQR with the state penalty $Q_k=I$, input weight \(R_k=3I\), and $P_N=1.3$. Starting from \(x_0=0.744\), which is outside the safe zone, our controller drives the state into the safe zone in one step and maintains it there thereafter under deterministic dynamics, for any feasible \(m_k\). In contrast, under deterministic dynamics, this unconstrained
LQR reduces the tracking error exponentially but does not guarantee one-step entry into the safe zone.%
Under stochastic disturbances, our controller may still
violate the safe zone because \(w_k\) is unobserved
when \(u_k\) is chosen%
; see Figs.~\ref{fig:sim_phase2},~\ref{fig:sim_controls2}.

\subsection{State-reference tracking}
We consider the two-dimensional system
\[
A=
\begin{bmatrix}
1.07 & 0.18\\
-0.10 & 1.03
\end{bmatrix},
\qquad
B=I,
\]
over a horizon \(N=140\), with initial condition $x_0=\begin{bmatrix}0.98 \\ -0.98\end{bmatrix}.$

In this example, we desire to keep the state within a box-constrained set. Thus we choose the following state cost:
\[
q_k(x)=
\begin{cases}
x^\top x, & x\in\mathcal X=\{x\in\mathbb R^2:\|x\|_\infty\le t_{\mathrm{box}}\},
\qquad\\
+\infty, & \text{otherwise},
\end{cases}
\]
for all $k=0...N-1$, with $t_{\mathrm{box}}=1$ and $p_N(x)=
\begin{cases}
x^\top P_Nx, & x\in\mathcal X,
\qquad\\
+\infty, & \text{otherwise},
\end{cases}$, with $P_N=diag(2,1.7)$. We choose a \emph{state-reference trajectory} \(x_{\mathrm d,k}\) so that it remains inside \(\mathcal X\) while staying close to its boundary.
We choose \(M_k=\operatorname{diag}(1,0.7),~ m_1=1,m_2=0.7\) for \(k=0,\ldots,N-1\), %
which satisfies the feasibility condition \eqref{eq:convexity_condition_method}.
From \eqref{eq:thm_pqr2}, we can compute $p_k$ and get, for $i=1,2:$
\[
[\nabla p_k^\ast(y)]_i=
\begin{cases}
\dfrac{y_i}{2(1+m_i)}, & \left|{y_i}\right|\le 2t_{\mathrm{box}}(1+m_i),\\[8pt]
t_{\mathrm{box}}\,\operatorname{sign}(y_i), & \text{otherwise}.
\end{cases}
\]

The backward centers thus satisfy
\(
s_k=\nabla p_k^\ast\!\left(2x_{\mathrm d,k}+2M_kA^{-1}s_{k+1}\right),
\quad k=N-1,\dots,0.
\)
with \(s_N=x_{\mathrm d,N}\). The control law is then given explicitly by
\[
u_k^\star
\!=\!\!
\nabla p_{k+1}^\ast\!\left(2A^{\!-\!\top}\!M_k\!(\!x_k\!-\!A^{\!-1}\!s_{k+1})\!+\!2(M_k\!+\!I)s_{k+1}\right)\!\!-\!Ax_k.
\]

\begin{figure}[t]
    \centering
      \includegraphics[width=0.8\linewidth]{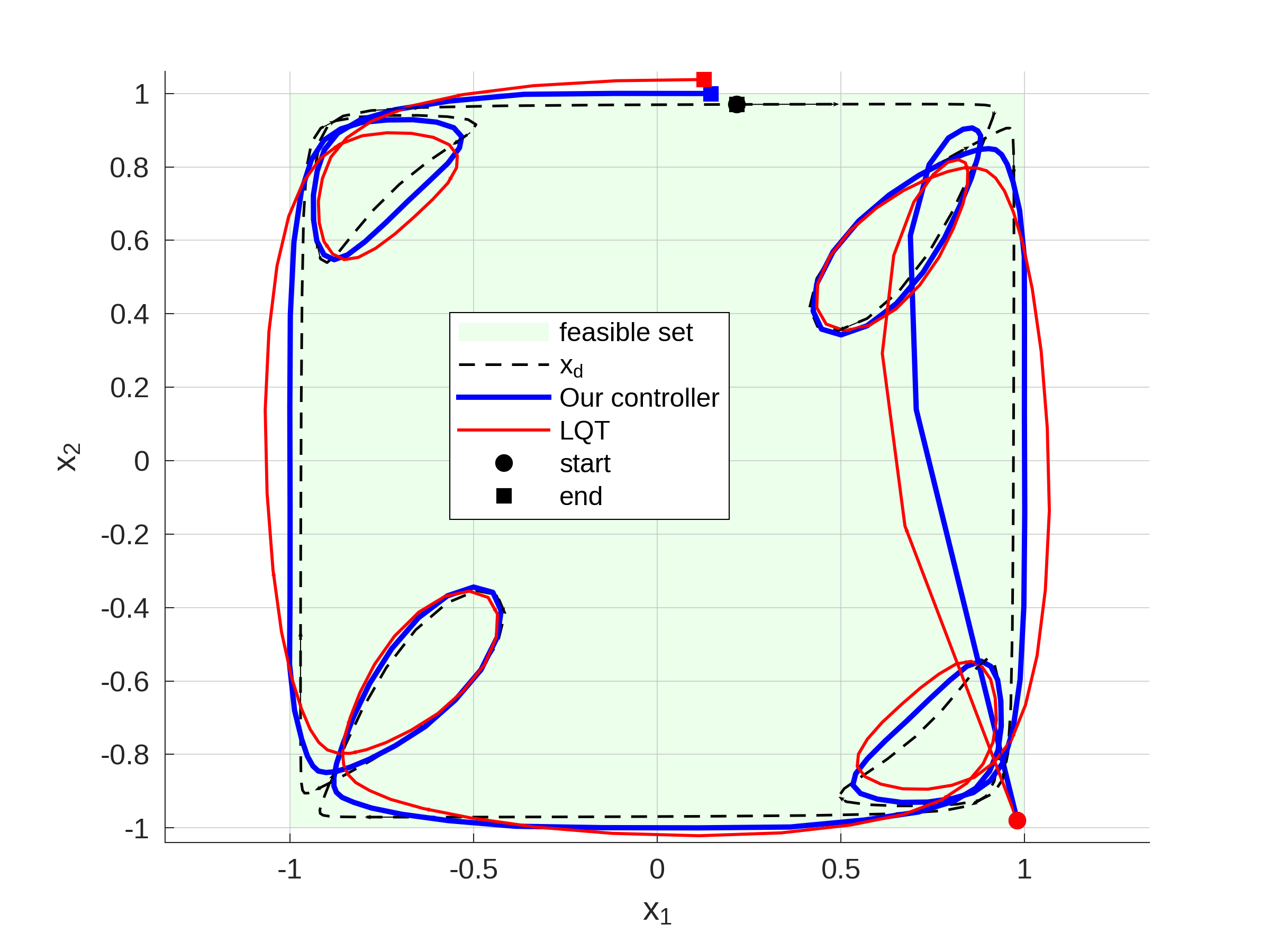}
    \caption{Phase portrait in the \((x_1,x_2)\)-plane. The figure shows the feasible box, the reference trajectory, and the mean closed-loop trajectories of the proposed Bregman controller and unconstrained LQT, averaged over \(100\) trials.}
    \label{fig:sim_phase}
\end{figure}

\begin{figure}[t]
    \centering
     \includegraphics[width=0.55\linewidth]{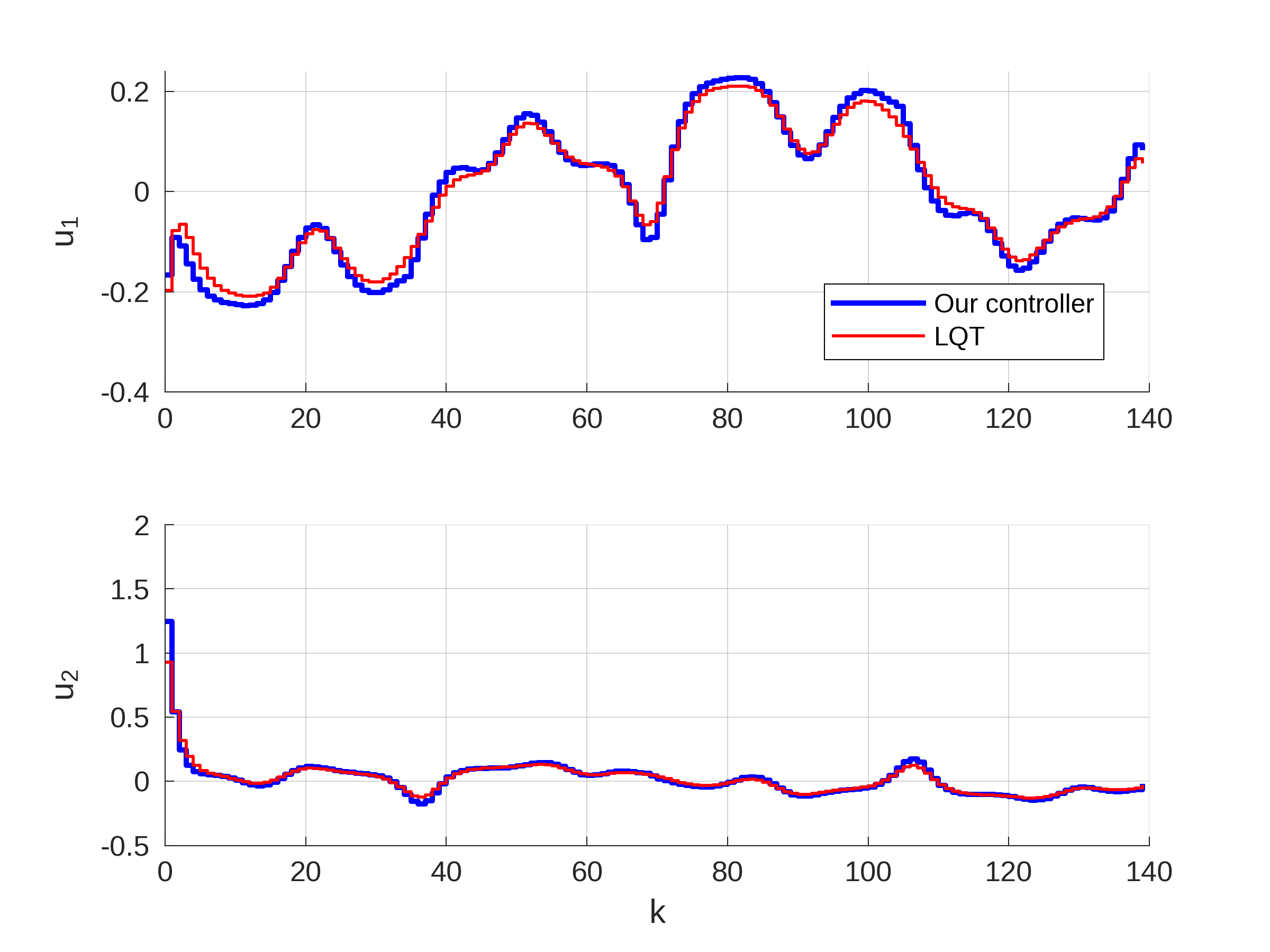}
    \caption{Control inputs versus time for the proposed Bregman controller and unconstrained LQT, averaged over \(100\) trials.}
    \label{fig:sim_controls}
\end{figure}

As a baseline, we compare against unconstrained LQT with the state penalty $Q_k=I$, input weight \(R_k=3I\) and terminal cost $P_N=diag(2,1.7)$. We report averaged results over \(100\) trials where each disturbance coordinate is sampled independently
from \(\mathcal N(0,0.01)\), symmetrically truncated to \((-h,h)\), $h=0.0132$. %
Under deterministic dynamics, our controller keeps the
trajectory inside the closed feasible set, whereas
unconstrained LQT violates the constraint.
Under the specified truncated disturbances, both controllers
exhibit violations, but our controller's boundary exceedance
is bounded by \(h\) almost surely; the largest observed
exceedances over \(100\) trials are \(0.0132\) for our
controller and \(0.0882\) for LQT; see Figs.\ref{fig:sim_phase},~\ref{fig:sim_controls}.  

\section{Conclusion}\label{sec:conc}
We extended finite-horizon LQT to nonquadratic convex costs using BDs. For feasible reference state--input trajectories, the problem reduces to the regulation problem with BD costs of \cite{ourpaper} and admits an explicit controller. For state-only references, we considered deterministic and stochastic dynamics and developed a different BD formulation that preserves a tractable Bellman recursion and recovers the classical LQT structure through a backward center recursion and an explicit, generally nonlinear, state-feedback law. Future work should focus on treating the over-actuated \((m>n)\) and under-actuated \((m<n)\) cases in greater depth.%
\bibliographystyle{IEEEtran}
\bibliography{refs}
\appendix

\subsection{Proof of Theorem~\ref{thm:controller_synthesis}}
\label{app:dp_det_draftflow}
\vspace{-1mm}
This is a proof sketch. The full proof which covers the case of nonquadratic function $m_k(x)$ is in the extended paper \cite[Appendix]{cdc2026extended}.

We prove Bellman closure by backward induction. Set $J_N(x_N,s_N)=D_{p_N}(x_N,s_N)\textcolor{black}{+c_N},~c_N=0,\quad s_N:=x_{\mathrm d,N},$
and assume that at step \(k+1\),
$J_{k+1}(x,s_{k+1})=D_{p_{k+1}}(x,s_{k+1})+c_{k+1}.$
Then the Bellman step $J_k(x,s_k)$ is
\begin{align}\label{eq:onestep_det}
\min_{u}\!\Big\{\!\!
D_{q_k}(x,x_{\mathrm d,k})\!+\!r_k(u)+D_{p_{k+1}}(Ax\!\!+\!\!Bu,s_{k+1})
\Big\}\!\!+\!\!
\textcolor{black}{{c_{k+1}}}.
\end{align}
\vspace{-5mm}

\textcolor{black}{At an attained minimizer, strict convexity
gives uniqueness, and stationarity gives}
\begin{equation}\label{eq:kkt_short_det}
0=\nabla r_k(u^\star)+B^\top\Big(\nabla p_{k+1}(Ax+Bu^\star)-\nabla p_{k+1}(s_{k+1})\Big).
\end{equation}
\textcolor{black}{where \(u^\star\) is the unique minimizer of \eqref{eq:onestep_det}. }Introduce $\xi:=\nabla p_{k+1}(Ax+Bu^\star)-\nabla p_{k+1}(s_{k+1}),$
so that \eqref{eq:kkt_short_det} becomes
\begin{equation}\label{eq:u_short_det}
u^\star=\nabla r_k^\ast(-B^\top\xi).
\end{equation}

Now, if Bellman closure holds at stage \(k\), i.e. $J_k(x)=D_{p_k}(x,s_k)+c_k,$
then the envelope theorem gives
$\nabla p_k(x)-\nabla p_k(s_k)
=
\nabla q_k(x)-\nabla q_k(x_{\mathrm d,k})+A^\top\xi.$
Using \(p_k(x)=q_k(x)+x^\top M_kx\), this becomes
\begin{equation}\label{eq:xi_short_det}
A^\top\xi
=
2M_kx-\nabla p_k(s_k)+\nabla q_k(x_{\mathrm d,k}).
\end{equation}
The center \(s_k\) is defined such that \(\xi=0\) at the center target \(x=A^{-1}s_{k+1}\). From \eqref{eq:xi_short_det}, this gives
$\nabla p_k(s_k)=\nabla q_k(x_{\mathrm d,k})+2M_kA^{-1}s_{k+1},$
which is \eqref{eq:thm_pqr1}. Therefore
$\xi=2A^{-\top}M_k(x-A^{-1}s_{k+1}).$
Substituting this and \eqref{eq:u_short_det} into
$Ax+Bu^\star=\nabla p_{k+1}^\ast\!\big(\xi+\nabla p_{k+1}(s_{k+1})\big)
$
yields exactly \eqref{eq:thm_pqr_grad}, and the controller becomes:

$\!\!\!\!u_k^\star(x_k)=\nabla r_k^\ast\!\Big(-2B^\top A^{-\top}M_k(x_k-A^{-1}s_{k+1})\Big),$
which is \eqref{eq:optimal_controller}.
{\color{black} Conversely, integrating \eqref{eq:thm_pqr_grad} and applying Fenchel duality,
together with \eqref{eq:completion_of_squares} and \eqref{eq:thm_pqr1}, verifies that \eqref{eq:optimal_controller} attains the
minimum in \eqref{eq:onestep_det},  completing the induction with 
\begin{align}
&J_k(x,s_k)=D_{p_k}(x,s_k)+c_k=c_{k+1}\nonumber\\
&\!+\!\min_{u}\!\Big\{\!\!
D_{q_k}(x,x_{\mathrm d,k})\!\!+\!\!r_k(u)\!\!+\!\!D_{p_{k+1}}(Ax\!\!+\!\!Bu,s_{k+1})
\Big\}.\label{eq:new222}
\end{align}}
Note that \eqref{eq:thm_pqr2} and \eqref{eq:completion_of_squares} imply, for some constant \(\bar c_k\) independent of \(x\),
$D_{p_k}(x,s_k)=D_{q_k}(x,x_{\mathrm d,k})
+
D_{m_k}(x,\tilde s_k)+\bar c_k,$
$\tilde s_k:=\nabla m_k^\ast\!\big(\nabla p_k(s_k)-\nabla q_k(x_{\mathrm d,k})\big),
$ which gives \(\tilde s_k=A^{-1}s_{k+1}\) by \eqref{eq:thm_pqr1}. \textcolor{black}{With $c_k=c_{k+1}-\bar c_k$}, \eqref{eq:new222} becomes
\begin{align}
D_{m_k}(x,\tilde s_k)
=
\min_u\Big\{r_k(u)+D_{p_{k+1}}(Ax+Bu,s_{k+1})\Big\}.\label{eq:38}
\end{align}
\vspace{-6mm}

\subsection{Choosing \texorpdfstring{$q_k$}{qk} in Problem~\ref{pb:noudB2}}\label{app:chooseq_imp}

When \(q_k\) and \(p_N\) are prescribed, the compatible input cost $r_k$ must satisfy \eqref{eq:thm_pqr_grad}. Differentiating \eqref{eq:thm_pqr_grad} yields
$\frac12 AM_k^{-1}A^\top
=
\nabla^2 p_{k+1}^\ast(\tilde\xi)
+
B\nabla^2 r_k^\ast(-B^\top\xi)B^\top,$
with $\tilde\xi:=\xi+\nabla p_{k+1}(s_{k+1})$. Hence for fully or over-actuated systems, a sufficient condition for the induced \(r_k^\ast\) to be convex is
\begin{equation}\label{eq:convexity_condition_method_mainapp}
\frac12 AM_k^{-1}A^\top-\nabla^2 p_{k+1}^\ast(\tilde\xi)\succ0
\qquad \forall\,\tilde\xi.
\end{equation}
\vspace{-4mm}

\textcolor{black}{From \eqref{eq:thm_pqr2}, $
\nabla^2p_{k+1}^*(\tilde\xi)
=\bigl[\nabla^2q_{k+1}(x)+2M_{k+1}\bigr]^{-1},
\quad x=\nabla p_{k+1}^*(\tilde\xi),$} and \eqref{eq:convexity_condition_method_mainapp} is equivalent to
$M_k-A^\top M_{k+1}A
\prec
\frac12 A^\top \nabla^2 q_{k+1}(x)A
\quad \forall x,\forall k= 0\!\cdots\!N\!-\!1,$ ($M_N=0$), which is the reference-independent feasibility condition in \eqref{eq:convexity_condition_method}. The reverse design route (specifying \(r_k\) first and inducing \(q_k\)) is presented in \cite[Appendix]{cdc2026extended}, and the case of under-actuated systems is left for future work.

\subsection{Proofs of Proposition \ref{prop:certainty_equivalence} and Corollary~\ref{cor:stoch_controller}}
\label{app:stochastic_dp}
Let \(y_k:=Ax_k+Bu_k\). By \eqref{eq:dual_fusion_def},
we have $\nabla q_{k+1}(\tilde x_{\mathrm d,k+1})
=
\nabla q_{k+1}(x_{\mathrm d,k+1})+\nabla q_{k+1}(-w_k).$
Because \(q_{k+1}\) is even, \(\nabla q_{k+1}\) is odd, and because \(w_k\) is symmetric, we get \(\mathbb E[\nabla q_{k+1}(-w_k)]=0\). Hence
$\mathbb E\!\left[D_{q_{k+1}}(y,\tilde x_{\mathrm d,k+1})\right]
=
D_{q_{k+1}}(y,x_{\mathrm d,k+1})+\bar C_{k+1},$
where \(\bar C_{k+1}\) is independent of \(y\).

Now, for some fixed centers $\tilde t_k$ to be determined, impose the quadratic-gap form in \eqref{eq:V}, i.e., $V_{k+1}(x,\tilde t_{k+1})=D_{m_{k+1}}(x,\tilde t_{k+1}),~~
m_{k+1}(x)=x^\top M_{k+1}x$,
$J_{k+1}(x,\tilde t_{k+1})=V_{k+1}(x,\tilde t_{k+1})+c_{k+1},$ for $k=0\cdots N-1$, and with $M_N=0,$ $V_N=J_N=0$. %
Since \(\mathbb E[w_k]=0\),
$\mathbb E[V_{k+1}(y+w_k,\tilde t_{k+1})]
=
D_{m_{k+1}}(y,\tilde t_{k+1})+\tilde C_{k+1},$
with \(\tilde C_{k+1}\) independent of \(y\). \textcolor{black}{With this, we conclude \eqref{eq:prop}.} Thus, the Bellman step at time $k$ is 
$
J_k(x_k,\tilde t_{k})\!=\!
\min_{u_k}\!\Big\{
\!r_k(u_k)\!+\!D_{q_{k+1}}(y_k,x_{\mathrm d,k+1})\!+\!D_{m_{k+1}}(y_k,\tilde t_{k+1})
\!\Big\}\textcolor{black}{\!+c_{k+1}\!\!+\!\!\bar C_{k+1}\!\!+\!\!\tilde C_{k+1}}.
$ Set \(p_{k+1}:=q_{k+1}+m_{k+1}\) and $t_{k+1}:=\nabla p_{k+1}^\ast\!\Big(
\nabla q_{k+1}(x_{\mathrm d,k+1})+\nabla m_{k+1}(\tilde t_{k+1})
\Big).$
By \eqref{eq:completion_of_squares}, $D_{q_{k+1}}\!(y_k,x_{\mathrm d,k+1})\!+\!D_{m_{k+1}}\!(y_k,\tilde t_{k+1})
\!=\!
D_{p_{k+1}}\!(y_k,t_{k+1})\!+\!\hat C_{k+1},$
where \(\hat C_{k+1}\) is independent of \(y_k\). Thus \textcolor{black}{with $c_k=c_{k+1}
+\bar C_{k+1}+\tilde C_{k+1}+\hat C_{k+1},$} the imposed quadratic-gap form must therefore satisfy %
\(
D_{m_k}(x_k,\tilde t_k)
\!=\!
\min_{u_k}\Big\{r_k(u_k)\!+\!D_{p_{k+1}}(Ax_k+Bu_k,t_{k+1})\Big\},
\)
which is exactly the deterministic gap recursion \eqref{eq:38} for $t_k\equiv s_k$ for $k<N$ (with $t_N=x_{\mathrm d_N}=s_N$, \(\tilde t_k=A^{-1}s_{k+1}\)). This gives the same center recursion \eqref{eq:thm_pqr1}, the same Riccati-like identity \eqref{eq:thm_pqr_grad}, and therefore the same controller \eqref{eq:optimal_controller}.

\end{document}